\documentclass[journal]{IEEEtran}
\usepackage{stfloats}
\usepackage{graphicx}    
\usepackage{cite}
\usepackage{caption}
\usepackage{tikz}
\usepackage{pgfplots}
\pgfplotsset{compat=1.16}
\usetikzlibrary{arrows.meta, positioning, fit, backgrounds, calc}
\usepackage{amsmath}
\usepackage{booktabs}
\usepackage{siunitx}
\usepackage{bm}
\DeclareSIUnit\ops{OPS}
\DeclareSIUnit\sample{Sa}
\usepackage{xurl}
\usepackage[hidelinks]{hyperref}
\begin{document}

\title{ruApps: Radio Unit Applications for RF-Edge Intelligence and Control in O-RAN}

\author{%
  Azuka Chiejina$^1$, Xiaowen Tian$^1$, Kevin Chuang$^2$, Suresh Venkatesh$^1$, and Vijay K. Shah$^1$ \\
  $^1$North Carolina State University, Raleigh, USA and $^2$Analog Devices, MA, USA 
}

\maketitle


\begin{abstract}
Open RAN has steadily moved programmability toward the radio: rApps and xApps optimize the network from the RAN Intelligent Controllers, and dApps bring real-time inference into the Distributed Unit (DU). One tier remains closed. The Radio Unit (RU) is where radio-frequency (RF) signals are generated and observed, where the power amplifier accounts for a substantial share of radio power consumption, and where calibration, linearization, and spectrum state originate; yet its internal capabilities remain largely inaccessible to third-party applications. In this article, we develop \emph{Radio Unit applications (ruApps)}, a concept introduced by the Open Compute Project, into a governed application model for intelligence at the RF edge. A ruApp executes in a managed environment on the O-RU, using approved platform services to observe RF state, process it locally, and request bounded radio actions. We examine the data, control, and timing boundaries that motivate RU-local execution, present several ruApp use cases spanning energy efficiency, RF situational awareness, calibration, sensing, and massive-MIMO processing, and propose a reference architecture comprising governing principles, three logical planes, and embedded and accelerated compute profiles. An analytical digital predistortion case study shows that exporting the oversampled transmit waveform at 16-bit I/Q precision would require 15.7~Gb/s per transmit chain, compared with 6.85~Gb/s for four compressed downlink streams. It further illustrates how feedback-transfer and iterative-control overhead influence the placement of DPD adaptation between the RU and DU. We conclude with implementation challenges and a roadmap for ruApps adoption.
\end{abstract}

\begin{IEEEkeywords}
O-RAN, AI-RAN, radio unit, ruApps, dApps, digital predistortion, energy efficiency, spectrum sensing.
\end{IEEEkeywords}

\section{Introduction}
\label{sec:introduction}

The Open Radio Access Network (O-RAN) has turned the base station into a programmable system. Disaggregation into Central, Distributed, and Radio Units (CU, DU, RU), open interfaces, and the RAN Intelligent Controllers (RICs) allow operators and third parties to deploy data-driven control as software~\cite{tripathi2025fundamentals}. With each step, intelligence has moved closer to the radio. In the non-real-time RIC, rApps handle policy and training over seconds; xApps in the near-real-time RIC control radio resources over 10--1000~ms; and distributed applications (dApps) execute at the CU/DU, where they access user-plane data and frequency-domain I/Q samples for sub-10~ms inference and control~\cite{doro2022dapps}. dApps are now the subject of O-RAN next Generation Research Group reports and open runtime implementations~\cite{Polese2026dApps,o2026ocudu}.

This progression stops at the O-RAN 7.2x fronthaul. Below it, the O-RU still runs as a closed box. It hosts the digital front end (DFE), crest-factor reduction (CFR), digital predistortion (DPD), the power amplifier (PA) and its observation receiver, calibration engines, timing, and thermal state. Depending on its configuration (see Table \ref{tab:ru_split_variants}), it may also perform digital beamforming, downlink precoding (the defining feature of a Category~B O-RU), and, in the DMRS-based enhanced uplink options, channel estimation~\cite{oran_wg4_cus}. These are the signals and controls that set the radio's linearity, energy consumption, spectral cleanliness, and health. They are tuned by O-RU vendor firmware that operators cannot extend and researchers cannot reach, the same ``secret sauce'' problem dApps set out to solve one tier higher in O-DU/O-CU~\cite{doro2022dapps}. 

\begin{figure}[!t]
    \centering
    \includegraphics[width=\columnwidth]{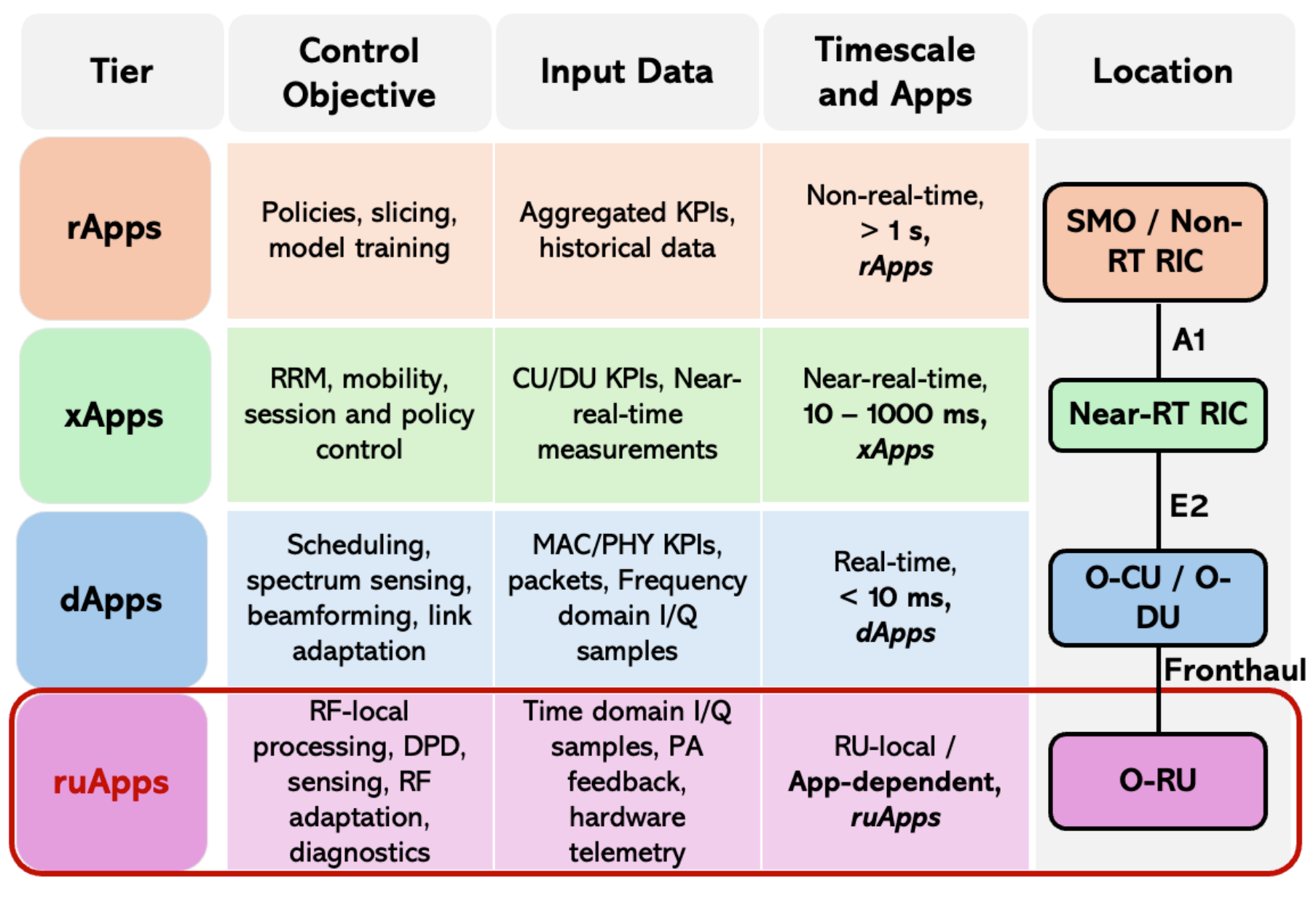}
    \caption{The O-RAN application tiers extended to the radio. ruApps execute in the O-RU, where RF observations, PA feedback, and radio telemetry originate.}
    \label{fig:airan_tiers}
    \vspace{-0.1in}
\end{figure}

In 2025, the Open Compute Project (OCP) first introduced \emph{Radio Unit applications (ruApps)}, applications hosted on the RU through a Radio Abstraction Interface (RAI), as a way to open this last tier~\cite{ocp_rai_2025}. That proposal, however, leaves open what a ruApp may observe and control, how it is governed, how it relates to dApps, and which functions belong in the RU. This article addresses these questions. As shown in Fig.~\ref{fig:airan_tiers}, ruApps complete the O-RAN application stack:

\vspace{2mm}
\noindent\fbox{\parbox{0.96\columnwidth}{\small
\textbf{Definition.} A \emph{ruApp} is a software application that runs in a managed execution environment on the O-RU and uses approved platform services to observe RF state, process it locally, and request \emph{bounded} radio actions.}}
\vspace{1mm}

ruApps are not defined by a faster control loop. What sets them apart is \emph{where they run}: next to data and actuators that exist only inside the radio. A ruApp that classifies interference may report every few milliseconds, and one that re-identifies a PA model may update every few seconds. Both belong in the RU because their inputs do. Equally important, opening the RU does not mean exposing it. Third-party code that can alter a transmitter is a legitimate concern for operators, regulators, and vendors, so governance is a core part of the ruApp model rather than an afterthought. ruApps run on the O-RU's compute resources, from an embedded CPU or NPU in the RF SoC to a GPU or accelerator (Section~\ref{subsec:profiles}). They are onboarded as signed software packages, and the O-RU retains final authority over its resources, protected data, and radio controls (Section~\ref{subsec:principles}).

This article makes four contributions. \emph{First}, we characterize the data, control, and timing boundaries of the 7.2x split to identify when intelligent functions require RU-local execution and when DU-based or cooperative processing remains feasible (Section~\ref{sec:why}). \emph{Second}, we present a catalog of ruApp use cases and the observations, actions, and compute profiles each requires (Section~\ref{sec:usecases}). \emph{Third}, we propose a reference architecture built on governing principles, three logical planes, capability profiles, and a placement rule that decides when a function belongs in a ruApp, a dApp, or both (Section~\ref{sec:architecture}). \emph{Fourth}, we quantify the case for an energy-aware DPD ruApp on a commercial-grade 7.2x configuration (Section~\ref{sec:casestudy}), and we outline the challenges and the road ahead for the practical implementation and adoption of ruApps
(Section~\ref{sec:challenges}).
\section{Why ruApps?}
\label{sec:why}
The 7.2x split decides which functions run in the RU. It does not decide which of their signals and controls an application can reach~\cite{oran_wg4_cus}. Five properties make the RU a distinct, and sometimes the only, place to run radio intelligence.

\textbf{(1) Observations that exist only in the RU.} In the uplink, the RU removes the cyclic prefix, performs the FFT, and sends frequency-domain I/Q to the DU for the resource sections configured in the C-plane~\cite{oran_wg4_cus}. Interference outside those sections, or between scheduled transmissions, may not be seen by a DU-resident application. In the downlink, the oversampled, crest-factor-reduced waveform that drives the PA is created inside the RU and never crosses the fronthaul (Section~\ref{sec:casestudy}). PA observation-receiver captures, supply and thermal state, and calibration loopbacks are likewise radio-internal. The functional configuration adds further differences, summarized in Table~\ref{tab:ru_split_variants}. Category~B supports RU-side downlink precoding, while DMRS-based enhanced uplink configurations additionally perform channel estimation and beamforming within the RU. Depending on the implemented spatial processing, per-antenna observations and intermediate channel estimates may remain internal to the radio. Note that frequency-domain I/Q is not inherently less informative than time-domain I/Q. The loss comes from selective transport, spatial combining, compression, and the absence of hardware-specific signals.

\begin{table}[!t]
    \centering
    \caption{Representative O-RAN 7.2x configurations and potential ruApp capabilities.}
    \label{tab:ru_split_variants}
    \footnotesize
    \setlength{\tabcolsep}{3pt}
    \renewcommand{\arraystretch}{1.1}
    \begin{tabular}{@{}p{0.19\columnwidth}p{0.36\columnwidth}p{0.41\columnwidth}@{}}
        \toprule
        \textbf{Config.} & \textbf{RU-side processing} & \textbf{Potential ruApp opportunity} \\
        \midrule
        Category A & RF, DFE, lower PHY; DL precoding in DU & PA feedback, DPD/energy adaptation, calibration, spectrum monitoring \\
        Category B & Supports RU-side DL precoding and associated spatial processing & Beam monitoring, available spatial observations, array calibration \\
        DMRS-BF-NEQ & RU-side DMRS channel estimation and UL beamforming; DU equalization & Local channel estimates, spatial features, interference analysis \\
        DMRS-BF-EQ & RU-side DMRS channel estimation, UL beamforming, and equalization & Intermediate channel information, receiver monitoring, beam-related inference \\
        \bottomrule
    \end{tabular}
    \vspace{1mm}

    \parbox{0.96\columnwidth}{\footnotesize\emph{Note:} DMRS-BF-NEQ and DMRS-BF-EQ are enhanced uplink-processing variants of Category~B (No Equalization and Equalization,  respectively). Listed ruApp opportunities are conditional on supported radio functions and exposed observation/control interfaces; they are not guaranteed by the O-RU configuration~\cite{oran_wg4_cus}.}
\end{table}

\textbf{(2) Direct access to RF actuators.} DPD coefficients, PA bias, supply modes such as envelope tracking, gain, and calibration routines are controlled inside the RU and are not exposed through the Open Fronthaul user plane~\cite{oran_wg4_cus}. Beamforming differs: in weight-based beamforming, the O-DU can provide beamforming weights to the O-RU through C-plane section extensions, whereas DMRS-based uplink beamforming computes weights within the RU. Thus, the need for RU-local programmability depends on whether the required controls and intermediate states are accessible through existing interfaces. For PA-related functions, where the actuator and feedback sensor are co-located, the RU remains the natural place to close the loop.

\textbf{(3) Closing loops where the hardware is.} For a loop that starts and ends in the RU, a DU-hosted controller adds two fronthaul crossings:
\begin{equation}
\begin{aligned}
T_{\mathrm{DU}}^{\mathrm{loop}} &= T_{\mathrm{obs}} + T_{\mathrm{FH,UL}} + T_{\mathrm{proc,DU}} + T_{\mathrm{FH,DL}} + T_{\mathrm{act}},\\
T_{\mathrm{RU}}^{\mathrm{loop}} &= T_{\mathrm{obs}} + T_{\mathrm{proc,RU}} + T_{\mathrm{act}},
\end{aligned}
\label{eq:ru_du_latency}
\end{equation}
where $T_{\mathrm{obs}}$ is observation acquisition, $T_{\mathrm{FH}}$ the transfer in each direction, $T_{\mathrm{proc}}$ computation and data movement, and $T_{\mathrm{act}}$ actuation. A faster DU processor may offset transport overhead, but iterative algorithms such as scalar-feedback DPD can incur repeated RU--DU exchanges for sequential coefficient trials unless the trial sequence is executed locally or batched.

\textbf{(4) Less transport, more privacy.} Many radio-local analytics need raw samples as input but produce only compact output: a feature vector, an interference class, an alarm, a health score. Processing in the RU sends results instead of waveforms, reducing fronthaul and management traffic in the same way dApps reduced E2 traffic~\cite{doro2022dapps}, and keeping RF captures that may carry user information inside the radio.

\textbf{(5) Software instead of firmware.} Today, improving a DPD model, adding a band-specific diagnostic, or tuning energy-saving behavior requires a firmware release from the radio vendor. ruApps turn these into managed applications that can be onboarded, versioned, rolled back, and validated independently of the radio's telecommunications path. This allows operators to adopt new algorithms, such as neural predistortion~\cite{DPDTarver}, at software speed, and opens the radio to the research community.

\section{ruApp Use Cases}
\label{sec:usecases}

We select use cases that depend on at least one distinctive property of the RU: RF, DFE, or lower-PHY observations; access to PA or radio-control state; data volumes that are expensive to export; or a bounded local response. If a function can be served efficiently above the fronthaul, a dApp or higher tier is the simpler choice. Table~\ref{tab:usecases} summarizes the catalog and the compute profile each use case needs.

\begin{table*}[!t]
\centering
\caption{Representative ruApp use cases, their RU-local inputs and actions, compute profile, and placement.}
\label{tab:usecases}
\footnotesize
\setlength{\tabcolsep}{4pt}
\renewcommand{\arraystretch}{1.1}
\begin{tabular}{@{}p{0.17\textwidth}p{0.25\textwidth}p{0.24\textwidth}p{0.1\textwidth}p{0.17\textwidth}@{}}
\toprule
\textbf{Use case} & \textbf{RU-local observations} & \textbf{Output or bounded action} & \textbf{Profile} & \textbf{Placement} \\
\midrule
Energy-aware PA operation & PA observation receiver, DFE/DPD state, supply mode, temperature & DPD coefficients, PA operating mode, linearity and energy report & Embedded & RU; cooperative policy with DU/RIC \\
RF situational awareness and PIM detection & Bounded RF/I/Q captures, DL transmission context, interference telemetry & Spectrum occupancy, PIM detection/classification, interference features & Embedded / accel. & RU detection; dApp fusion \\
Interference and PHY security & RF/I/Q captures, timing, channel state & Jamming/spoofing alarms, RF fingerprints, pre-approved mitigation & Embedded / accel. & RU detection; mitigation coordinated at DU/RIC \\
Calibration and fast recovery & Calibration and loopback data, timing, temperature & Invoke approved routine, validate, restore & Embedded & RU \\
Radio health and predictive maintenance & Forward/reflected power, VSWR, temperature, supply current, DFE and fault telemetry & Fused health indicators, anomaly classification, degradation trends & Embedded / accel. & RU monitoring; SMO/rApp maintenance \\
ISAC feature extraction & Synchronized Tx references and Rx captures & Range--Doppler features, detections & Embedded / accel. & RU features; fusion in dApp \\
Full-array uplink processing & Per-antenna I/Q, DMRS/SRS, channel estimates & Neural channel estimation, combining weights & Accelerated & RU when UL spatial processing is local; otherwise DU \\
Array calibration and spatial nulling & Element-level array state, coherent captures & Element corrections, direction estimates, null requests & Accelerated & RU; cross-cell policy above \\
\bottomrule
\end{tabular}
\vspace{1mm}

\parbox{0.96\textwidth}{\footnotesize\emph{Note:} ``Embedded'' denotes a CPU/NPU integrated with the radio SoC; ``accelerated'' denotes GPU, FPGA, or companion-accelerator resources in a higher-performance O-RU (Section~\ref{subsec:profiles}).}
\end{table*}

\textbf{Energy and RF linearity.} The PA is among the largest consumers of radio energy, and its efficiency is limited by how far it can be driven toward compression while meeting adjacent-channel and unwanted-emission limits~\cite{3gpp_bs_rf_38104}. Linearization and supply modulation, such as envelope tracking, set this trade-off. A ruApp can combine observation-receiver measurements, DPD state, temperature, and traffic descriptors to select or adapt the PA operating point and its predistorter, and report the resulting linearity and energy, while the platform verifies that every change remains within emission limits. Higher tiers contribute what the RU cannot see: an rApp can set energy policy and manage model lifecycles, and a dApp can supply traffic and scheduling context. We examine the observation and timing requirements of this use case in Section~\ref{sec:casestudy}.

\textbf{RF situational awareness.} dApps have demonstrated real-time spectrum sharing and uplink interference detection using the I/Q available at the DU~\cite{santhi2025interforan}. A ruApp extends their view to resources and RF observations not ordinarily transported to the DU. This creates opportunities for passive intermodulation (PIM) detection and classification by correlating uplink interference signatures with downlink transmission activity and available RF telemetry. Local processing can export compact interference features and suspected PIM events for cross-cell analysis by dApps. Because such detectors can be targeted by adversaries, mitigation remains separate from detection and requires authorization.

\textbf{Calibration and health.} Energy-saving features that put carriers or antenna paths to sleep increase the importance of fast, verified wake-up. A ruApp can invoke approved calibration routines after sleep or temperature drift, validate their outcomes, and restore known-good settings. Beyond individual sensor thresholds, AI-assisted fusion of RF observations with forward/reflected power, temperature, supply current, and voltage standing wave ratio (VSWR) measurements can identify correlated degradation patterns in PAs, connectors, and antenna paths. Such indicators could support early fault detection and predictive maintenance, with maintenance decisions coordinated through the SMO.

\textbf{Sensing and massive MIMO.} Base stations can also act as radars when transmit references and receive captures are synchronized. A ruApp can extract delay--Doppler features locally and leave multi-radio fusion to a dApp. In Category~B and DMRS-based radios, where RU-side spatial processing is supported, accelerated ruApps can perform neural channel estimation, array calibration, and spatial interference analysis using locally available antenna observations and intermediate channel information. Exporting such data to the DU may increase fronthaul traffic, making RU-local processing attractive when the required observations are not otherwise transported.

\section{A Reference Architecture for ruApps}
\label{sec:architecture}

\begin{figure}[!t]
    \centering
    \includegraphics[width=\columnwidth]{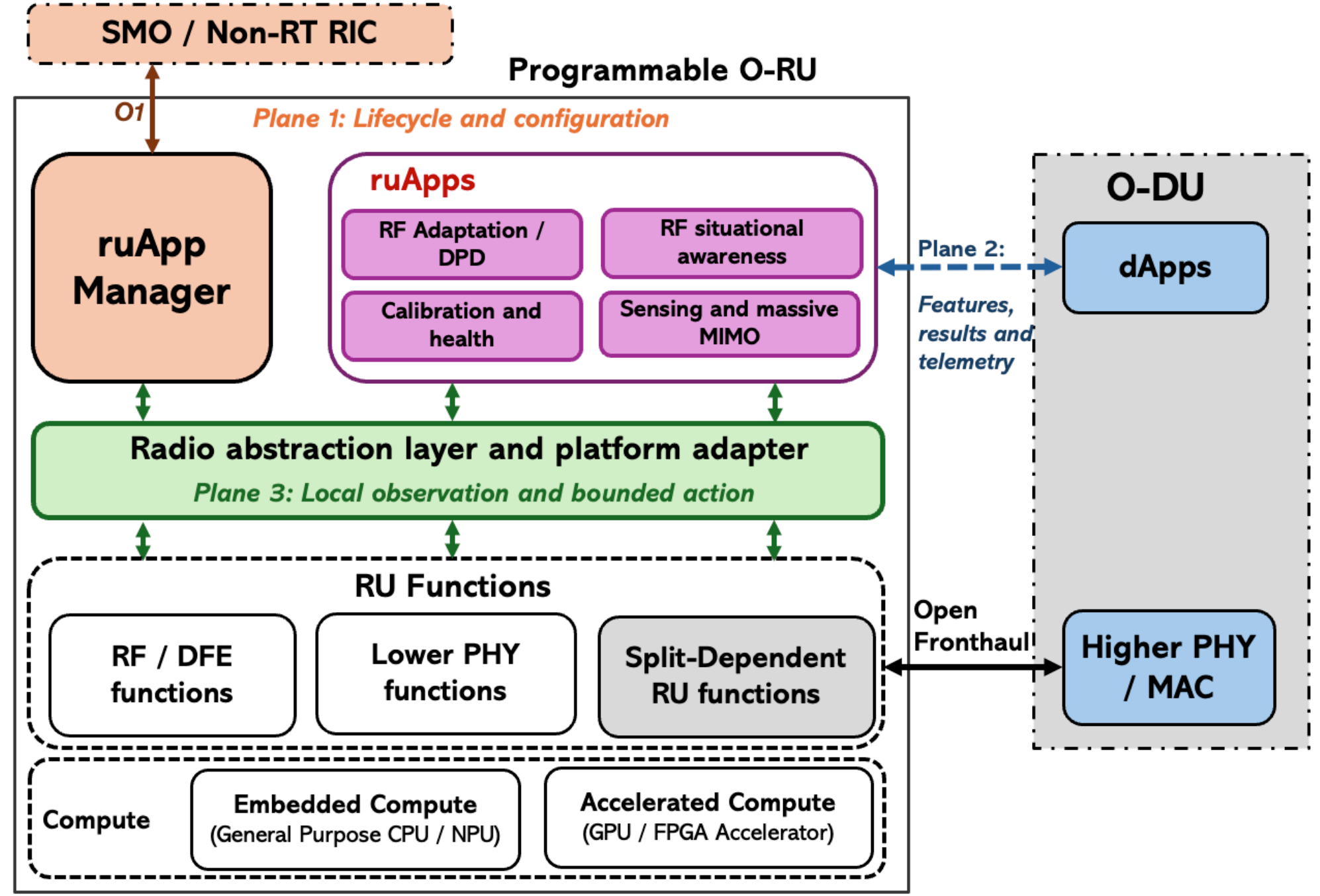}
    \caption{Proposed programmable O-RU and its three logical planes. Plane~1 carries lifecycle and configuration from the SMO to the ruApp manager. Plane~2 exports features, results, and telemetry to dApps. Plane~3 remains inside the O-RU, where the radio abstraction layer and platform adapter mediate every observation and bounded action.}
    \label{fig:ruapp_architecture}
\end{figure}

Fig.~\ref{fig:ruapp_architecture} shows the proposed programmable O-RU. ruApps run beside, not inside, the radio's telecommunications path and reach RF and PHY functions only through a radio abstraction layer, for which OCP RAI provides a starting point~\cite{ocp_rai_2025}. Below, we describe the principles that govern this layer, its three logical planes, the compute profiles it must span, and how ruApps cooperate with dApps.

\subsection{Governing Principles}
\label{subsec:principles}

\begin{itemize}
    \item \emph{Platform authority.} The O-RU decides admission, resource allocation, access to protected data, action validation, and fallback. Higher tiers may configure, coordinate, or request, but they cannot override it.
    \item \emph{Service-mediated access.} ruApps call logical services (``capture 2~ms of observation-receiver data,'' ``apply coefficient set $\theta$'') rather than registers, direct memory access (DMA) engines, drivers, or firmware.
    \item \emph{Declared contract.} Each signed package declares its identity, required capabilities, compute and memory budget, requested observations and actions, timing class, and fallback.
    \item \emph{Telecommunications priority.} C/U/S-plane processing and radio management always take precedence; a ruApp that misses a deadline or exceeds its budget is throttled or disabled, never allowed to stall the radio.
    \item \emph{Evidence and reversibility.} Every action, model version, outcome, and failure is logged, and the radio can always return to a validated baseline.
\end{itemize}

These principles enable graded authority. A read-only ruApp, such as a spectrum monitor, needs only observation rights. A ruApp that adjusts DPD, gain, calibration, or beams receives an action catalog with explicit ranges, preconditions, and conflict rules. For example, the platform rejects a coefficient update that would violate adjacent-channel leakage limits~\cite{3gpp_bs_rf_38104} regardless of what the application requests.

\subsection{Three Logical Planes}
\label{subsec:planes}

A single interface cannot carry lifecycle commands, exported intelligence, and sample-rate radio access, because their timing, volume, and security requirements are incompatible. We therefore separate three planes.

\emph{Plane~1: Lifecycle and configuration.} It connects the SMO to a ruApp manager in the O-RU for onboarding, capability discovery, configuration, policy, updates, rollback, and provenance. It should reuse and extend the O-RAN management plane and O1 instead of creating a parallel stack.

\emph{Plane~2: Features, results, and telemetry.} It supports bidirectional exchange of RF features, classifications, events, telemetry, and authorized requests between ruApps and dApps. We propose a logically isolated application-data channel over existing O-RU--O-DU Ethernet fronthaul, with provisioned bandwidth, traffic prioritization, and access control to protect conventional C/U/S-plane traffic. This requires new message semantics and compatible endpoints, since Open Fronthaul does not standardize ruApp--dApp exchanges. Emerging interfaces such as E3~\cite{Polese2026dApps,doro2022dapps} could support DU-side integration; latency guarantees remain to be validated.

\emph{Plane~3: Local observation and bounded action.} It remains inside the O-RU and connects ruApps to platform services. It carries bounded RF, DFE, and lower-PHY observations with metadata (source, timestamp, calibration state, quality), approved action requests, validation results, and fallback evidence. A platform adapter translates these logical services to vendor-specific hardware and enforces authorization, range checks, and conflict handling. Plane~3 is implementation-specific beneath a common service contract and requires no change to the Open Fronthaul user plane.

These planes also define timing classes: radio-local loops that never leave the O-RU (Plane~3), feature events to a dApp with sub-10~ms targets where supported (Plane~2), operational telemetry over tens of milliseconds to seconds (Plane~2), and lifecycle operations over seconds and longer (Plane~1). Each platform declares which classes it can guarantee.

\subsection{Capability Profiles}
\label{subsec:profiles}

O-RUs vary widely in processing capacity and internal observations. Our architecture therefore defines capability contracts rather than prescribing hardware. An \emph{embedded profile} uses bounded CPU/NPU, memory, and capture resources for lightweight inference, diagnostics, and control. An \emph{accelerated profile} provides GPU, FPGA, or companion processing for wideband and full-array workloads, subject to power and thermal limits. An adjacent-compute option supports workloads that exceed RU resources at the cost of additional transport. Admission requires both \emph{functional portability}, meaning that the necessary observations and actions are available, and \emph{computational portability}, meaning that the workload meets its deadline within the available resource budget.

\subsection{Placement and Cooperation with dApps}
\label{subsec:placement}

ruApps complement dApps; they do not compete with them. The DU has scheduling context, multi-cell visibility, and usually more compute, whereas the RU has the RF signals and actuators. Placement is decided per processing stage by three questions: (i)~\emph{Data:} does the DU receive the required observation, given the split configuration, transported sections, and compression? (ii)~\emph{Control:} is the actuator reachable from outside the RU through an authorized interface? (iii)~\emph{Timing:} does the full loop in Equation~\eqref{eq:ru_du_latency} meet the stage's deadline, including repeated iterations? If any answer forces the stage into the RU, it is a ruApp by necessity. If not, placement is an efficiency trade-off among compute, transport, and energy, and the DU or RIC is often the simpler choice. Many applications are \emph{cooperative}: a ruApp acquires observations and applies actions locally, while a dApp performs fusion, heavy optimization, or scheduling. In the energy example, an rApp sets policy and model lifecycle, a dApp contributes traffic and multi-radio context, and the ruApp observes the PA and requests a validated operating state that the platform may accept or reject.


\begin{figure*}[!t]
    \centering
    \includegraphics[width=0.89\textwidth]{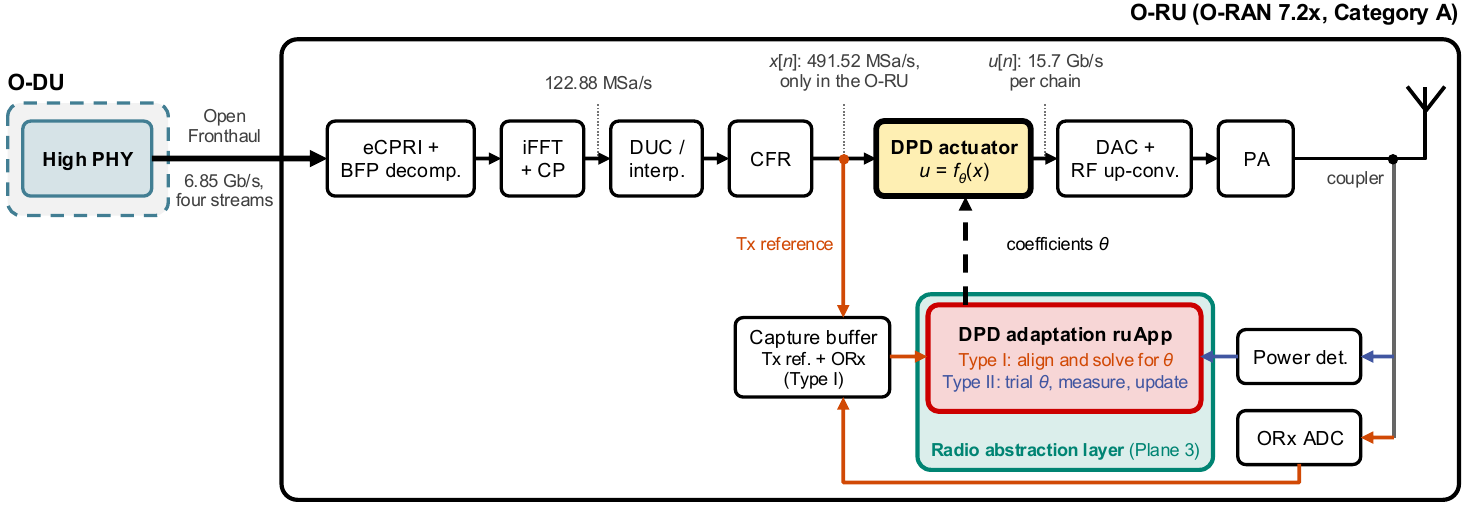}
    \caption{DPD processing in a Category~A O-RU with adaptation implemented as a ruApp. The predistorter operates on the oversampled post-CFR waveform $x[n]$, which exists only in the O-RU. The ruApp reads I/Q captures (Type~I) or scalar measurements such as OOB power (Type~II) and returns coefficients $\theta$, all through the radio abstraction layer (Plane~3).}
    \label{fig:dpd_flow}
\end{figure*}
\section{Case Study: Programmable DPD Adaptation}
\label{sec:casestudy}

We now quantify the data and timing boundaries for the energy-aware PA ruApp. Consider a Category~A O-RAN 7.2x configuration representative of a commercial deployment, an OCUDU O-DU with a Benetel RAN550 O-RU: a 100~MHz carrier at 30~kHz subcarrier spacing (273~PRBs, 3,276 subcarriers, 4,096-point FFT at 122.88~MSa/s, 28,000 OFDM symbols/s), four downlink streams, two uplink streams,  block-floating-point (BFP9) compression, and a 10~Gb/s Ethernet fronthaul.

\textbf{Fronthaul versus PA waveform.} With 16-bit I and Q, a full-band frequency-domain symbol carries 104,832~bits per stream. BFP9 reduces it to 61,152~bits, so four full-band downlink streams require 6.85~Gb/s of I/Q payload, which fits a single 10~GbE link~\cite{oran_wg4_cus}. Inside the RU, however, the signal is transformed to the time domain, interpolated, and crest-factor-reduced into a $4\times$ oversampled waveform at 491.52~MSa/s. This is the waveform the predistorter actually acts on (Fig.~\ref{fig:dpd_flow}). Exporting it at 16-bit I/Q would require \textbf{15.7~Gb/s for a single transmit chain} and \textbf{62.9~Gb/s for four}, more than nine times the entire compressed downlink fronthaul. Moving DPD to the DU would therefore require moving iFFT, upconversion, and CFR too, effectively undoing the 7.2x split. The inline actuator stays in the RU; published pipelined implementations process each sample with a latency of 12--26 clock cycles, approximately 24--53~ns at 491.52~MHz~\cite{DPDTarver}.

\textbf{Where should adaptation run?} Unlike the conventional DPD actuator, which must operate on the RU-local transmit waveform, coefficient adaptation offers opportunities for programmable execution. Existing RUs already adapt DPD coefficients as the PA heats, ages, or changes operating point. The proposed ruApp paradigm would expose supported feedback observations and authorized coefficient updates to new adaptation algorithms, allowing their processing to execute locally or cooperatively. Two feedback approaches illustrate the resulting placement trade-offs. 

\emph{Type~I (I/Q feedback)} captures a transmit reference and the PA output through the observation receiver, aligns the corresponding samples, and estimates updated DPD coefficients. Conventional memory-polynomial (MP) models can use least-squares (LS) estimation~\cite{DPDIa}, while neural-network (NN) models require parameter optimization or retraining~\cite{DPDIb, DPDIc}. The complete update includes feedback acquisition, sample alignment, coefficient estimation, and application of the updated coefficients. If adaptation executes remotely, the required I/Q observations must be transferred from the RU to the processing engine, and the resulting coefficients returned through an appropriate control interface. For illustration, a 0.5~ms capture at 491.52~MSa/s contains 245,760 complex samples per signal. At 16-bit I/Q precision, exporting PA feedback alone requires 7.864~Mbits, corresponding to 0.786~ms of ideal serialization at 10~Gb/s or 7.864~ms with 1~Gb/s of allocated capacity. Exporting both the transmit reference and PA feedback doubles these values.

\emph{Type~II (scalar feedback)} avoids acquiring the full PA-output waveform by optimizing DPD coefficients using scalar measurements such as out-of-band (OOB) power or adjacent-channel power ratio (ACPR). Representative approaches include reinforcement-learning-based model extraction~\cite{DPDIIa} and stochastic optimization driven by scalar RF measurements~\cite{DPDIIb}. Unlike Type~I methods, their adaptation overhead depends strongly on the number and duration of iterative measurements. For illustration, 600 trials measured over one OFDM symbol each require approximately 21.4~ms of observation time, increasing to 300~ms if each measurement occupies a 0.5~ms slot, before accounting for computation and coefficient application. If a DU-hosted optimizer requires sequential coefficient commands and returned measurements, an assumed additional round-trip overhead of 0.1--0.5~ms per trial would add 60--300~ms across 600 trials. Batching trials or executing the trial sequence locally could reduce repeated communication, although the latter would retain coefficient application and measurement control within the RU. Consequently, the placement decision depends on the complete adaptation loop rather than optimizer computation alone.

These analytical scenarios assume an available observation/control interface, specified transport capacity and per-trial overhead, and idealized execution; actual update times additionally depend on data movement, packetization, synchronization, and implementation-specific processing delays.

\begin{figure}[!t]
    \centering
    \includegraphics[width=\columnwidth]{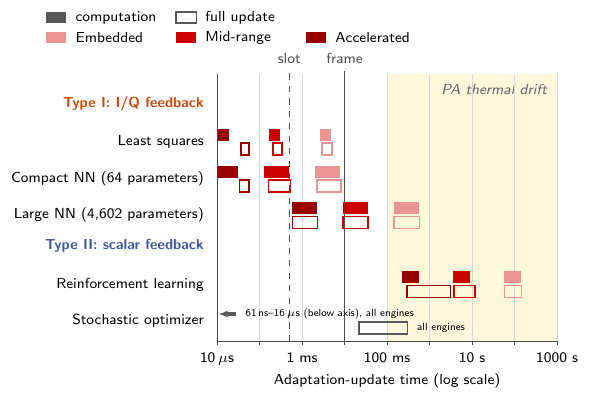}
    \caption{Analytical DPD adaptation-update times under three illustrative compute configurations: embedded (3.93~GOPS), intermediate (62.9~GOPS), and accelerated (1~TOPS). Filled bars show computation; outlined bars show the full update, including feedback acquisition and coefficient application. The shaded region illustrates a representative PA thermal-drift timescale.}
    \label{fig:dpd_adapt}
    \vspace{-0.2in}
\end{figure}

Fig.~\ref{fig:dpd_adapt} compares analytical adaptation-update times using operation estimates derived from~\cite{DPDIa,DPDIb,DPDIc,DPDIIa,DPDIIb}, assuming 5--20 training epochs for Type~I NN methods and symbol-to-slot measurement durations for Type~II methods. The embedded and mid-range engines assume 8 and 128 operations per cycle at 491.52~MHz, respectively, while the accelerated engine assumes 1~TOPS. LS and compact NN adaptation may suit embedded ruApps, whereas larger NN and reinforcement-learning workloads can benefit from acceleration or cooperative processing. Stochastic optimization requires only 61~ns--16~$\mu$s of estimated computation, making RF measurements the dominant update cost. Thus, faster computation offers limited benefit when repeated observations or remote coefficient trials dominate. These optimistic estimates exclude memory stalls and scheduling overhead.


\textbf{Takeaway.} Waveform-rate DPD actuation remains in the RU, while coefficient adaptation offers programmable placement choices. Embedded ruApps can handle local feedback and lightweight adaptation, whereas larger models may benefit from acceleration or DU-assisted optimization. In cooperative operation, ruApps retain local observation and authorized coefficient application, with platform-side validation, emission constraints, and fallback to the vendor's baseline algorithm.

\section{Challenges and the Road Ahead}
\label{sec:challenges}

\textbf{Vendor adoption.} As with dApps~\cite{doro2022dapps}, the strongest objection is commercial: radio internals embody vendor intellectual property. The ruApp model addresses this concern in three ways. Vendor-developed ruApps can remain proprietary while running on the same platform; the abstraction layer exposes logical services rather than implementation details; and operator policy controls which applications, observations, and actions each radio class allows. Participation by RF silicon vendors in defining the abstraction, as in OCP RAI, is a strong indicator that the RU need not remain monolithic.

\textbf{Safe control and conflict management.} A ruApp that adjusts DPD, gain, or beams changes what the radio emits. Bounded action catalogs, platform-side validation, and deterministic fallback are necessary but not sufficient. Conflicts also arise \emph{across} tiers, for example a dApp scheduling around interference that a ruApp is simultaneously nulling, or an rApp energy policy that conflicts with a ruApp's linearity target. The pre-action and post-action conflict mitigation envisioned for xApps and dApps~\cite{doro2022dapps,Polese2026dApps} must be extended down to the radio, together with timestamps and validity intervals for exported features.

\textbf{Security and supply chain.} The platform must treat every ruApp as untrusted until authenticated and must keep constraining it afterward. This requires signed packages and models, secure boot and attestation, least-privilege access, resource isolation, retention controls for RF captures, and audit logs for every action. Learned detectors must also be robust to adversarial inputs.

\textbf{Portability and resources.} The same 7.2x compliance does not imply the same internal observations, and the same observations do not imply the same compute. Standardizing capability descriptions (observation formats, rates, timestamps, action ranges, timing classes) together with conformance tests and replay-based developer tools is essential for a ruApp ecosystem. ruApps also share memory bandwidth, power, and thermal headroom with PHY processing, so evaluations must report data movement and energy, not just inference speed.

\textbf{Standardization path.} Rather than a new standalone interface, ruApps can reuse the M-plane and O1 for lifecycle management (Plane~1), align feature export with dApp interfaces under study in the O-RAN nGRG~\cite{Polese2026dApps} (Plane~2), and build the local service contract on RAI (Plane~3). Agreeing on terminology and the relationship between ruApps, RAI, and existing O-RU management is the first step.

\subsection{Open O-RUs and an Experimental Roadmap}
\label{subsec:roadmap}
Open-source O-RUs provide a foundation for validating the proposed ruApp architecture. SORU implements a Category~A O-RU with FPGA processing and embedded Linux, interoperating with OCUDU and commercial 5G devices~\cite{zhao2026soru}. Although it does not yet support RAI or a ruApp runtime, it provides a starting point for developing observation, control, and execution services. Our architecture and placement analysis require experimental validation. We envision four steps: (1)~characterize the 7.2x processing pipeline, accessible RF observations, and compute, memory, and latency headroom; (2)~implement protected Plane~3 services for bounded I/Q captures, RF telemetry, and PA feedback where supported; (3)~progress from read-only ruApps for spectrum awareness and diagnostics to bounded-control applications for DPD adaptation and calibration; and (4)~evaluate matched RU-resident, DU-resident, and cooperative implementations, including conventional and AI-assisted RF diagnostics, in terms of detection accuracy, adaptation latency, fronthaul traffic, compute utilization, and energy consumption. Experiments across Category~A, Category~B, and enhanced uplink configurations would assess architectural portability and application-placement trade-offs.

\section{Conclusions}
\label{sec:conclusion}

We presented ruApps as a governed application paradigm that extends O-RAN programmability into the Radio Unit. By examining the data, control, and timing boundaries of the 7.2x split, we identified opportunities for RU-local intelligence and proposed a three-plane architecture supporting bounded radio access and cooperation with higher application tiers. Our analytical DPD case study highlighted how waveform availability, feedback transport, and iterative-control overhead influence application placement. Future work will validate these capabilities on programmable O-RUs, with the goal of enabling extensible RF-edge intelligence without compromising radio reliability.

\section*{Acknowledgment}
Generative AI tools were used to assist with manuscript drafting. The authors retain responsibility for the technical arguments, assumptions and final manuscript content.

\bibliographystyle{IEEEtran}
\bibliography{ruapps/reference}

\vspace{2mm}
\noindent\textbf{Azuka Chiejina} is a Ph.D. student at North Carolina State University. His research focuses on Open RAN and wireless systems.

\vspace{2mm}
\noindent\textbf{Xiaowen Tian} is a Ph.D. student at North Carolina State University. Her research interests include wireless signal processing and millimeter-wave systems.

\vspace{2mm}
\noindent\textbf{Kevin Chuang} is a Technology Leader at Analog Devices. His interests include RF systems and wireless communications.

\vspace{2mm}
\noindent\textbf{Suresh Venkatesh} is an Assistant Professor at North Carolina State University. His research focuses on RF circuits, phased arrays, and integrated sensing and communications.

\vspace{2mm}
\noindent\textbf{Vijay K. Shah} is an Assistant Professor at North Carolina State University and directs the NextG Wireless Lab. His research focuses on Open RAN and AI-native wireless systems.

\end{document}